\documentclass[10pt]{article}
\usepackage{arxiv}
\usepackage[T1]{fontenc}
\usepackage[utf8]{inputenc}
\usepackage{amsmath,amssymb}
\usepackage{graphicx,booktabs,multirow}
\usepackage{microtype,needspace}
\usepackage[authoryear,round,sort]{natbib}
\bibpunct{(}{)}{;}{a}{,}{,}
\usepackage[font=small,labelfont=bf]{caption}
\usepackage[colorlinks=true,linkcolor=black,citecolor=blue,urlcolor=blue,bookmarksnumbered=true]{hyperref}
\hypersetup{pdftitle={An interpretable algorithm unrolling network inspired by Laplace norm for fault diagnosis of rotating machinery},pdfauthor={Haoran Sun, Jinduo Zhang, Tianyu Han, Lei Qian and Xi Shi}}
\newcommand{\tnorm}[1]{\vert\!\vert\!\vert #1 \vert\!\vert\!\vert}

\renewcommand{\shorttitle}{\footnotesize LaplaceMENet for fault diagnosis of rotating machinery}
\title{An interpretable algorithm unrolling network inspired by Laplace norm for fault diagnosis of rotating machinery}
\author{Haoran Sun, Jinduo Zhang, Tianyu Han, Lei Qian and Xi Shi\textsuperscript{*}\\[5pt]
  \normalfont School of Mechanical Engineering, Shanghai Jiao Tong University\\
  \normalfont Shanghai 200240, China\\[4pt]
  \normalfont\small\textsuperscript{*}Corresponding author: Xi Shi, \href{mailto:xishi@sjtu.edu.cn}{xishi@sjtu.edu.cn}}
\date{}

\begin{document}
\maketitle

\begin{abstract}
When applying intelligent fault diagnosis (IFD) to rotating machinery, most conventional deep learning models suffer from limited interpretability in their architectural design. To address this issue, this study proposes an interpretable unrolling network inspired by the Laplace norm, called the LaplaceMENet. First, the iterative difference soft thresholding (IDST) algorithm for solving the sparse coding optimization problem with Laplace norm regularization is unrolled into a neural network architecture. The features extracted at each unrolling layer can be interpreted as estimates of sparse coefficients. Second, a multi-layer energy extraction mechanism is introduced to fully exploit the sparse features obtained from multiple unrolling layers. Since the backbone of LaplaceMENet inherits prior knowledge from the regularization Laplace norm minimization problem, the proposed network is inherently interpretable. Finally, extensive experiments on the PU bearing, WT-Planetary gearbox, and BJTU-RAO bogie datasets demonstrate that, compared with several state-of-the-art IFD models, LaplaceMENet achieves superior diagnostic performance across different training set sizes and noise levels.
\end{abstract}


\section{Introduction}\label{sec:introduction}
Effective intelligent fault diagnosis (IFD) models can assist maintenance in making reliable decisions by rapidly identifying fault types and fault locations, thereby enabling timely maintenance actions and reducing maintenance costs \citep{Hou2025JVC,11151557}. Consequently, the development of reliable IFD models for rotating machinery has attracted significant attention in both academia and industry \citep{hakim2023systematic, 10965830}. Generic deep learning (DL) models, such as convolutional neural network (CNN), residual network (ResNet), Transformer, and their variants, have been widely applied to IFD of rotating machinery. However, the architectures of these models are predominantly designed through empirical trial-and-error or by incorporating architectural components from existing networks \citep{10759650}. Conventional DL models generally lack inherent interpretability in their architectural design, which limits their further development and deployment in fault diagnosis of rotating machinery.

Interpretable neural networks have attracted increasing attention because they can provide more reliable and trustworthy diagnostic results \citep{Li2026JVC}. Existing interpretable models can generally be classified into two categories, namely post hoc interpretability and ante hoc interpretability \citep{10257663,Wang2025JVC}. Regarding post hoc interpretability, class activation mapping (CAM)-based techniques and their variants are used to identify the regions of the input signal that contribute most to diagnostic decisions, thereby explaining the underlying basis of the model predictions \citep{li2023multilayer,10931774}. Besides, SHapley Additive exPlanations (SHAP) has also been introduced to evaluate the importance of frequency-domain information \citep{11151253}. However, these post hoc approaches are applicable only to trained models and do not provide interpretability for the architectural design itself \citep{yuan2025interpretable}. 

Ante hoc interpretability aims to improve model transparency from the perspective of architectural design. Motivated by regular convolution mechanisms, several studies have incorporated domain knowledge from signal processing into deep learning models by replacing conventional convolutional kernels with physically meaningful wavelets or Sinc functions. So, the convolution results exhibit explicit physical interpretations, thereby improving the interpretability of the feature extraction process. For example, \citet{ZHONG2025102761} designed a convolutional layer based on the Sinc function, enabling the extraction of both high-frequency and low-frequency features through multi-scale convolutional kernels. \citet{REN2026113417} parameterized the Db6 wavelet and proposed a convolutional neural network based on learnable Daubechies wavelets for fault diagnosis of high-speed train bogies. \citet{WKN} proposed WaveletKernelNet (WKN), which replaces the first layer of standard CNN or ResNet architectures with wavelet-based convolutional layers, such as Morlet and Mexhat wavelets. \citet{TFN} proposed a time-frequency network (TFN), which embeds time-frequency transform (TFT) into convolutional layers as trainable preprocessing modules. The main limitation of these models is that interpretable convolutional layers are typically introduced only in the first or the initial few layers, while the remaining network components follow CNN or ResNet architectures. As a result, the overall interpretability of the model is weakened.

In recent years, algorithm unrolling networks provide a new perspective on ante hoc interpretability by unrolling each iteration of an iterative optimization algorithm into a network layer \citep{10004834}. \citet{gregor2010learning} were the first to unroll the iterative soft thresholding algorithm (ISTA) into a neural network architecture referred to as the learned ISTA (LISTA). The network architecture is directly derived from iterative algorithms, thereby effectively addressing the lack of transparency in most neural networks \citep{wang2020model}. \citet{NISTA-Net} proposed NISTA-Net, which was constructed by unrolling the nested iterative soft thresholding algorithm (NISTA) and applied to IFD of rotating machinery. \citet{CISTA-Net} parameterized the dictionary with convolutional operators and unrolled the resulting convolutional iterative shrinkage-thresholding algorithm (CISTA) into a neural network named CISTA-Net. \citet{wang2025unrolled} presented LWU-Net by unrolling the lifting wavelet sparse denoising model with learnable lifting-wavelet dictionaries. These learnable dictionaries provide an accurate and efficient representation of fault features while requiring fewer trainable parameters. \citet{GADMM-Net} unrolled the alternating direction method of multipliers (ADMM) algorithm for the generalized convolutional sparse coding (GCSC) optimization problem into a neural network termed GADMM-Net.

By revisiting the sparse coding optimization problem and its associated iterative algorithms, other unrolled architectures can be derived, which have the potential to further improve diagnostic performance \citep{GADMM-Net}. Recently, the regularization Laplace norm minimization problem has been demonstrated to be effective in sparse signal extraction \citep{CUI10081378}. Inspired by this property, an algorithm unrolling network termed LaplaceMENet is developed, which integrates a Laplace norm unrolled module with a multi-layer energy extraction module. First, the iterative difference soft thresholding (IDST) algorithm is introduced to solve the sparse coding optimization problem with Laplace norm regularization. By unrolling each iteration of the IDST algorithm into a network layer, the Laplace norm unrolled module is obtained. Furthermore, to fully exploit sparse feature information from multiple unrolling layers, a multi-layer energy extraction module is introduced. Finally, the proposed network is trained using a joint loss function consisting of a classification loss (i.e., cross-entropy loss) and a reconstruction loss (i.e., mean squared error (MSE) loss). 

The main contributions of this article are presented below.

\begin{enumerate}
\renewcommand{\labelenumi}{(\arabic{enumi})}
\item A novel Laplace norm unrolled module is proposed by unrolling the IDST algorithm into a network architecture. To the best of our knowledge, this is the first study to unroll the IDST algorithm for the regularization Laplace norm minimization problem into an interpretable neural network architecture for IFD.
\item Each layer of the Laplace norm unrolled module extracts features that can be regarded as estimates of sparse coefficients, thereby providing a degree of physical interpretability. Meanwhile, a multi-layer energy extraction module is introduced to fully exploit multi-layer features.
\item Based on Laplace norm unrolled module and multi-layer energy extraction module, an interpretable fault diagnosis network named LaplaceMENet is constructed. Extensive experiments are conducted on two bearing datasets and one planetary gearbox dataset. The results demonstrate that LaplaceMENet exhibits well feature extraction capability and diagnostic performance.
\end{enumerate}
The remainder of this paper is organized as follows. Section~\ref{s2} introduces the sparse coding optimization problem with Laplace norm regularization. Section~\ref{s3} presents the proposed LaplaceMENet and its underlying principles. Section~\ref{s4} provides the experimental validation and comparative analysis of the proposed model. Finally, Section~\ref{s5} presents the conclusions and future research directions.

\section{Preliminary} \label{s2}
\subsection{Sparse coding optimization problem with Laplace norm regularization}
In the field of fault diagnosis, assuming the measured vibration signal
$\mathbf{y}\in\mathbb{R}^{n}$ can be modeled as
\begin{equation}
\mathbf{y}=\mathbf{A}\mathbf{x}+\mathbf{\epsilon},
\label{eq:observation}
\end{equation}
where $\mathbf{A}\in\mathbb{R}^{n\times m}$ denotes the dictionary,
$\mathbf{x}\in\mathbb{R}^{m}$ denotes the sparse representation corresponding to the signal where $m<n$, and $\mathbf{\epsilon}$ denotes the background noise. 

The Laplace norm is a nonconvex norm to relax the $l_0$-norm $\|\mathbf{x}\|_0$, and is defined as
\begin{equation}
\tnorm{\mathbf{x}}_{\gamma}
= \sum_{i=1}^{m} \left(1-e^{-\frac{|x_i|}{\gamma}}\right), \qquad \gamma > 0
\end{equation}
where $\gamma$ is the order of the Laplace norm. The Laplace norm can be considered an ideal relaxation of the $l_0$-norm. By adopting the Laplace norm as the regularization term,
the regularization Laplace norm minimization problem is formulated as
\begin{equation}
\mathbf{x}^{*}=\arg\min_{\mathbf{x}}
\left\{\|\mathbf{y}-\mathbf{A}\mathbf{x}\|_2^2
+\lambda\tnorm{\mathbf{x}}_\gamma\right\}.
\label{eq:laplace_sc}
\end{equation}

\begin{figure}[!htbp]
\centering
\includegraphics[width=.57\linewidth]{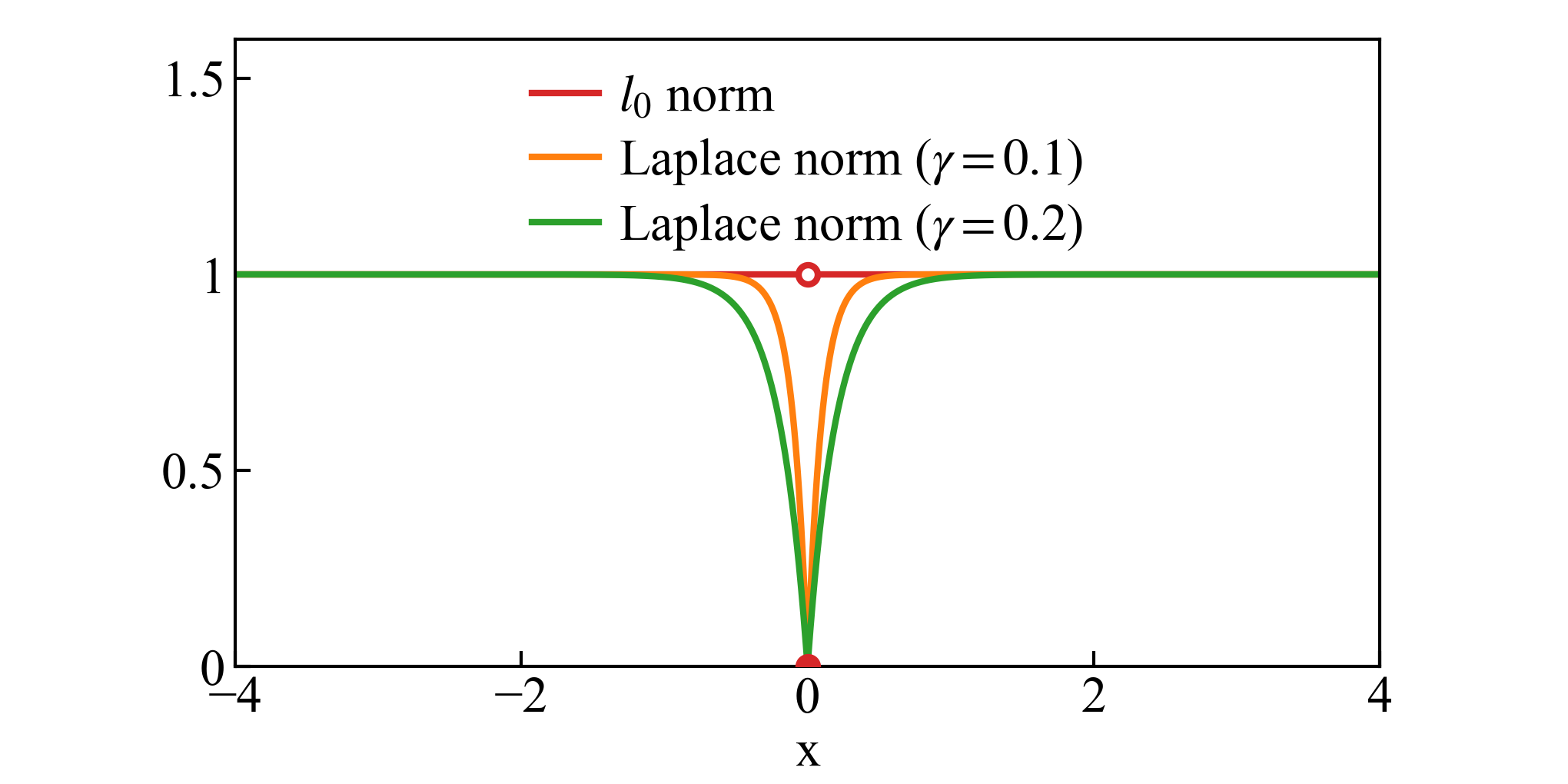}
\caption{Comparison of Laplace norm and the $l_0$-norm.}
\label{fig_norm}
\end{figure}

It has been theoretically proven that sparse signals can be extracted effectively by solving the regularization Laplace norm minimization problem \citep{CUI10081378}. As illustrated in Figure~\ref{fig_norm}, the Laplace norm provides an approximately unbiased estimation. Therefore, the Laplace norm is expected to provide sparsity promotion.

\section{Methodology} \label{s3}
\subsection{Laplace norm unrolled module}
Owing to the nonconvexity of the Laplace norm, the direct solver of problem in equation~(\ref{eq:laplace_sc}) is challenging. The iterative difference soft thresholding (IDST) algorithm is introduced to solve the above optimization problem. First, the corresponding operator is constructed as follows:
\begin{align}
C(\mathbf{x})
&= \|\mathbf{y}-\mathbf{A}\mathbf{x}\|_2^2
 + \lambda\tnorm{\mathbf{x}}_\gamma ,
\\
C(\mathbf{x}\mid\mathbf{u})
&= \|\mathbf{y}-\mathbf{A}\mathbf{x}\|_2^2
 + \lambda\tnorm{\mathbf{x}}_\gamma \notag\\
&\quad
 - \|\mathbf{A}\mathbf{x}-\mathbf{A}\mathbf{u}\|_2^2
 + \|\mathbf{x}-\mathbf{u}\|_2^2 .
\end{align}

\noindent Clearly, $C(\mathbf{x}|\mathbf{x}) = C(\mathbf{x})$. Assume that $\|\mathbf{A}\|_2\le1$, for any $\lambda > 0$, if $\mathbf{x}^*$ is the optimal solution of problem in equation~(\ref{eq:laplace_sc})
\begin{align}
C(\mathbf{x}\mid\mathbf{x}^*)
&= \|\mathbf{y}-\mathbf{A}\mathbf{x}\|_2^2
 + \lambda\tnorm{\mathbf{x}}_\gamma \notag\\
&\quad
 - \|\mathbf{A}\mathbf{x}-\mathbf{A}\mathbf{x}^*\|_2^2 \notag\\
&\quad + \|\mathbf{x}-\mathbf{x}^*\|_2^2 \notag\\
&\ge \|\mathbf{y}-\mathbf{A}\mathbf{x}\|_2^2
 + \lambda\tnorm{\mathbf{x}}_\gamma \notag\\
&= C(\mathbf{x}) \ge C(\mathbf{x}^*) = C(\mathbf{x}^*\mid\mathbf{x}^*).
\end{align}

\noindent After that, the function $C(\mathbf{x}|\mathbf{u})$ can be rewritten as
\begin{align}
C(\mathbf{x}\mid\mathbf{u})
&= \left\|\mathbf{x}-\left(\mathbf{u}+\mathbf{A}^{\top}(\mathbf{y}-\mathbf{A}\mathbf{u})\right)\right\|_2^2 \notag\\
&\quad
   + \lambda\tnorm{\mathbf{x}}_\gamma
   + \|\mathbf{y}\|_2^2 \notag\\
&\quad + \|\mathbf{u}\|_2^2
   - \|\mathbf{A}\mathbf{u}\|_2^2 \notag\\
&\quad
   - \left\|\mathbf{u}+\mathbf{A}^{\top}(\mathbf{y}-\mathbf{A}\mathbf{u})\right\|_2^2 \notag\\
&= \|\mathbf{x}-B(\mathbf{u})\|_2^2
   + \lambda\tnorm{\mathbf{x}}_\gamma \notag\\
&\quad
   + \|\mathbf{y}\|_2^2
   + \|\mathbf{u}\|_2^2 \notag\\
&\quad - \|\mathbf{A}\mathbf{u}\|_2^2
   - \|B(\mathbf{u})\|_2^2,
\end{align}
\noindent where $B(\mathbf{u}) = \mathbf{u} + \mathbf{A}^\top(\mathbf{y} - \mathbf{A}\mathbf{u})$. Based on the above derivations, a thresholding algorithm for solving problem (\ref{eq:laplace_sc}) can be reformulated as:
\begin{equation}
\mathbf{x}^{k} = \arg\min_{\mathbf{x}} \left\{\|\mathbf{x} - B(\mathbf{x}^{k-1})\|_2^2 + \lambda\tnorm{\mathbf{x}}_\gamma\right\}. 
\label{lapalce_it}
\end{equation} 
 
 The objective function of problem in equation~(\ref{lapalce_it}) is transformed into the difference of two convex functions $P_1(\mathbf{x})$ and $P_2(\mathbf{x})$, where
\begin{align}
P_1(\mathbf{x}) &= \|\mathbf{x} - B(\mathbf{x}^{k-1})\|_2^2 + \alpha\lambda\|\mathbf{x}\|_1, \\
P_2(\mathbf{x}) &= \alpha\lambda\|\mathbf{x}\|_1 - \lambda\tnorm{\mathbf{x}}_\gamma.
\end{align}
Thus, problem in equation~(\ref{lapalce_it}) can be rewritten as
\begin{equation}
\mathbf{x^{k}}=\arg\min_{\mathbf{x}}\left\{{P_1(\mathbf{x})-P_2(\mathbf{x})}\right\}
\end{equation}
\noindent Linearize $P_2(\mathbf{x})$ at $\mathbf{x}^{k-1}$:
\begin{equation}
\begin{split}
P_2(\mathbf{x}) \approx {}&P_2(\mathbf{x}^{k-1})\\
&+ \langle \nabla P_2(\mathbf{x}^{k-1}), \mathbf{x} - \mathbf{x}^{k-1} \rangle.
\end{split}\label{P1P2}
\end{equation}
\noindent Then the right hand side of (\ref{P1P2}) is used as surrogate of $P_2(\mathbf{x})$, and update $\mathbf{x}^{k}$ by solving
\begin{align}
\mathbf{x}^{k} &= \arg\min_{\mathbf{x}} \Big\{ P_1(\mathbf{x}) - P_2(\mathbf{x}^{k-1}) \notag\\
&\quad - \big\langle \nabla P_2(\mathbf{x}^{k-1}),\, \mathbf{x} - \mathbf{x}^{k-1} \big\rangle \Big\} \notag\\
&= \arg\min_{\mathbf{x}} \Big\{ \left\| \mathbf{x} - B(\mathbf{x}^{k-1}) - \frac{1}{2}\mathbf{v}(\mathbf{x}^{k-1}) \right\|_2^2 \notag\\
&\quad + \alpha\lambda \|\mathbf{x}\|_1 \Big\}
\label{laplace_soft}
\end{align}
 \noindent where $\mathbf{v}(\mathbf{x}^{k-1}) = (\alpha\lambda - (\lambda/\gamma)e^{-|\mathbf{x}^{k-1}|/\gamma} )\odot \operatorname{sign}(\mathbf{x}^{k-1})$ with $\odot$ denoting elementwise multiplication, and the optimal solution $\mathbf{x}^{k}$ of problem in equation~(\ref{laplace_soft}) can be obtained:
\begin{equation}
\mathbf{x}^{k} = \mathrm{Soft}_{\tfrac{\alpha\lambda}{2}}\!\left( B(\mathbf{x}^{k-1}) + \frac{1}{2}\mathbf{v}(\mathbf{x}^{k-1})\right) 
\end{equation}
\noindent where $\mathrm{Soft}(\cdot)$ represents the soft thresholding operator defined as
\begin{equation}
\mathrm{Soft}_\theta(\mathbf{x}) = \max(|\mathbf{x}| - \theta, 0) \odot \operatorname{sign}(\mathbf{x}) 
\end{equation}

The proposed unrolling architecture is derived from the iterative
procedure of the IDST algorithm for regularization Laplace norm minimization. By applying the variable substitution technique commonly used in algorithm unrolling \citep{9363511}, the iterative procedure can be reformulated as follows:
\begin{equation}
\mathbf{x}^{k} = \operatorname{S}_{\frac{\alpha\lambda_k}{2}}^k\left( \Phi_k\mathbf{x}^{k-1} + \mathbf{r}^{k}
+ \frac{1}{2}\,\mathbf{v}^{k}(\mathbf{x}^{k-1}) \right) ,
\label{eq:unroll_main}
\end{equation}
\begin{equation}
\mathbf{r}^{k} =
\begin{cases}
\Phi_1\,\mathbf{y} & k = 1,\\[2pt]
P_{k}\,\mathbf{r}^{k-1} & k \ge 2,
\end{cases}
\label{eq:residual}
\end{equation}
\begin{equation}
\mathbf{v}^{k}(\mathbf{x}^{k-1}) =
(\alpha\lambda_k
- \frac{\lambda_k}{\gamma}\, e^{-\frac{|\mathbf{x}^{k-1}|}{\gamma}})
\odot \operatorname{sign}(\mathbf{x}^{k-1}),
\label{eq:v_term}
\end{equation}
where $\mathbf{I}-\mathbf{A}^{\top}\mathbf{A}$ can be implemented by the
learnable convolutional dictionary $\Phi_k$ to convolve the sparse representation from the previous layer. The data-fidelity term $\mathbf{A}^{\top}\mathbf{y}$ is realized by using
the first response $\mathbf{r}^{1} = \Phi_1\mathbf{y}$, which
is computed only once and progressively downsampled by the average pooling
operator $P_k$ to match the temporal resolution of each subsequent layer. Projection operator $\operatorname{S}_\theta^k(\mathbf{x})=\mathrm{Soft}_\theta(P_k(\mathbf{x}))$. The fixed threshold
$\lambda$ is replaced with a set of learnable thresholds
$\lambda_k$ (initialized as $0.1$). The order of the Laplace norm $\gamma$ is $0.1$. The total number of unrolling layers $K$ is set to 3. Finally, a sparse output vector $\mathbf{x}^K$ that characterizes the signal can be obtained. The signal can be reconstructed through multiple deconvolution operators $D_k$ and the sparse vector:

\begin{equation}
\hat{\mathbf{y}} = D_1 D_2 \cdots D_{K} \mathbf{x}^K.
\end{equation}

In summary, the proposed module is derived from the optimization procedure of the IDST algorithm for solving the regularization Laplace norm minimization problem, which is essentially an iterative optimization process for sparse coefficients. By replacing the expert-dependent predefined parameters, such as $\mathbf{A}$ and $\lambda$, with learnable network parameters, the module gains more flexibility in extracting sparse features from the input signals. Finally, the Laplace norm unrolled module can be naturally interpreted as a sparse feature extraction network that establishes a mapping from the input signal to its corresponding sparse coefficients.

\begin{figure}[!htbp]
    \centering
    \includegraphics[width=.53\linewidth]{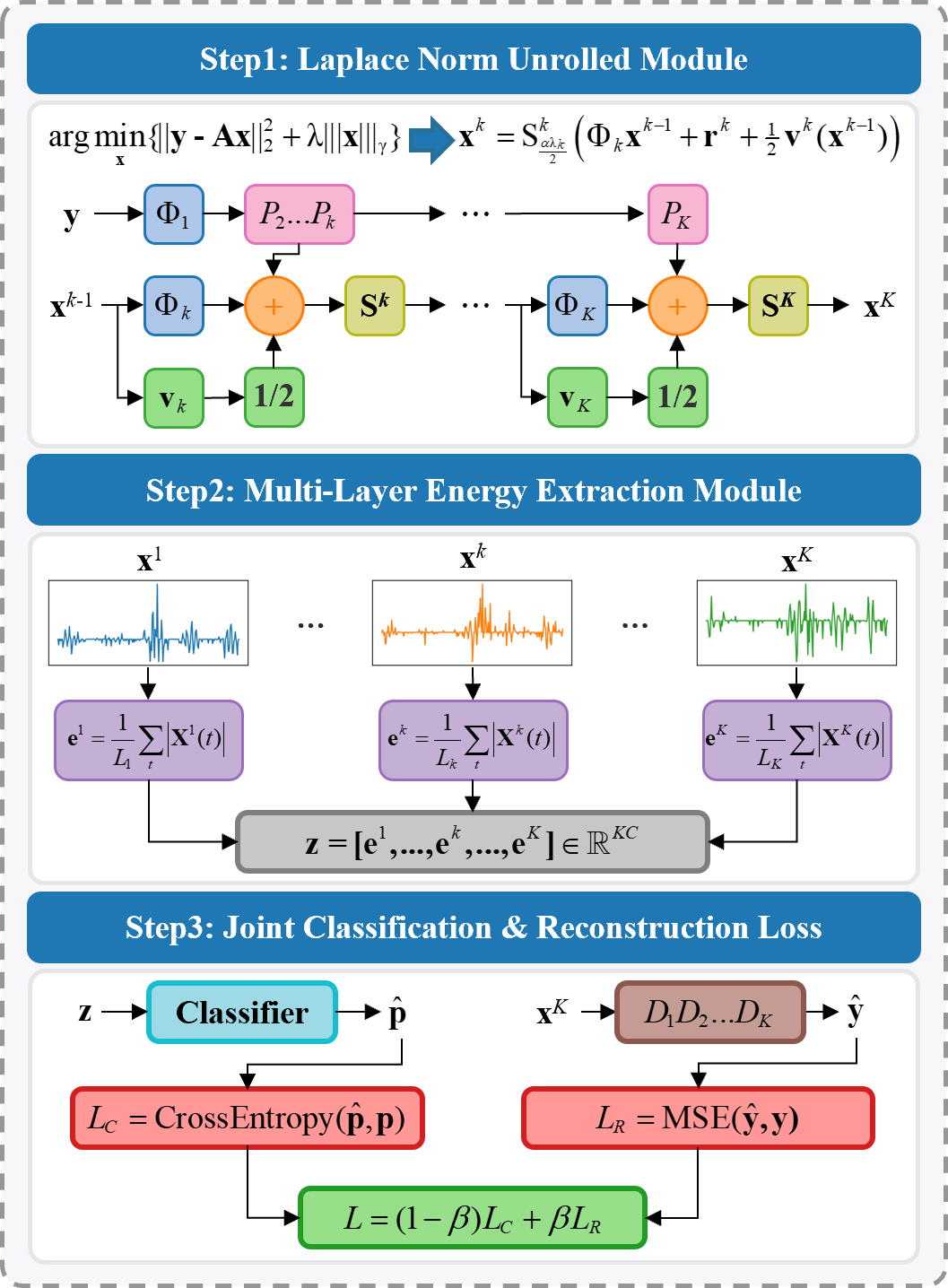}
    \caption{Schematic of the LaplaceMENet.}
    \label{fig:overview}
\end{figure}

\subsection{Multi-layer energy extraction module}
The sparse coefficients obtained from different layers contain rich and diverse fault-related features. Relying solely on features extracted from a single layer is insufficient to fully characterize the signal. Meanwhile, since the obtained sparse coefficients exhibit an alternating-sign characteristic, direct global averaging may lead to the cancellation of positive and negative responses, thereby obscuring the energy information associated with fault-induced impulses. Therefore, the first-moment energy of the sparse coefficients is calculated at each unrolled layer:

\begin{equation}
\mathbf{e}_c^{k} = \frac{1}{L_k}\sum_{t=1}^{L_k}\big|\mathbf{x}_c^{k}(t)\big|,\quad c=1,\dots,C.
\end{equation}
The resulting energy value directly reflects the activation strength of the sparse coefficients in the $c$-th channel of the signal. Subsequently, the energy vectors obtained from different unrolling layers are concatenated to form a multi-layer energy representation $\mathbf{z}=[\mathbf{e}^{1},...,\mathbf{e}^{k},...,\mathbf{e}^{K}]\in\mathbb{R}^{KC}$.
After that, the multi-layer energy representation is subsequently fed into a LayerNorm layer,  a dropout layer, a single fully connected layer, and a softmax layer, which together constitute the fault classifier.

\subsection{Loss function}
To ensure diagnostic accuracy while enhancing physical interpretability, a reconstruction loss is introduced as a physical constraint to encourage the sparse coefficients to retain fault-related information from the input signal. The resulting joint loss function is formulated as follows:
\begin{align}
L   &= (1-\beta)L_C + \beta L_R \\
L_C &= \operatorname{CrossEntropy}(\hat{\mathbf{p}}, \mathbf{p}) \\
L_R &= \mathrm{MSE}(\hat{\mathbf{y}}, \mathbf{y})
\end{align}
where $L_C$ represents the classification loss which is defined as the cross-entropy loss, $\hat{\mathbf{p}}$ is the predicted label vector, and $\mathbf{p}$ represents the true label vector. $L_R$ represents the reconstruction loss which uses the MSE loss, $\hat{\mathbf{y}}$ represents the reconstructed signal, and $\mathbf{y}$ is the input signal. $\beta$ denotes the weighting parameter. In this study, $\beta$ is set as 0.5. Based on the above descriptions, the overall architecture of the proposed LaplaceMENet is illustrated in Figure~\ref{fig:overview}.

\section{Experimental validation} \label{s4}
The effectiveness of the LaplaceMENet is comprehensively validated by using the PU bearing dataset, the WT-Planetary gearbox dataset, and the BJTU-RAO bogie dataset. Subsequently, comprehensive analyses are conducted to further evaluate the proposed model, including hyperparameter selection, model complexity evaluation, and features extracted by the unrolling layers.
\subsection{Data preparation}\label{sec:data}

\begin{figure}[!tbp]
\centering
\begin{minipage}[c]{.425\linewidth}
\centering
\includegraphics[width=\linewidth]{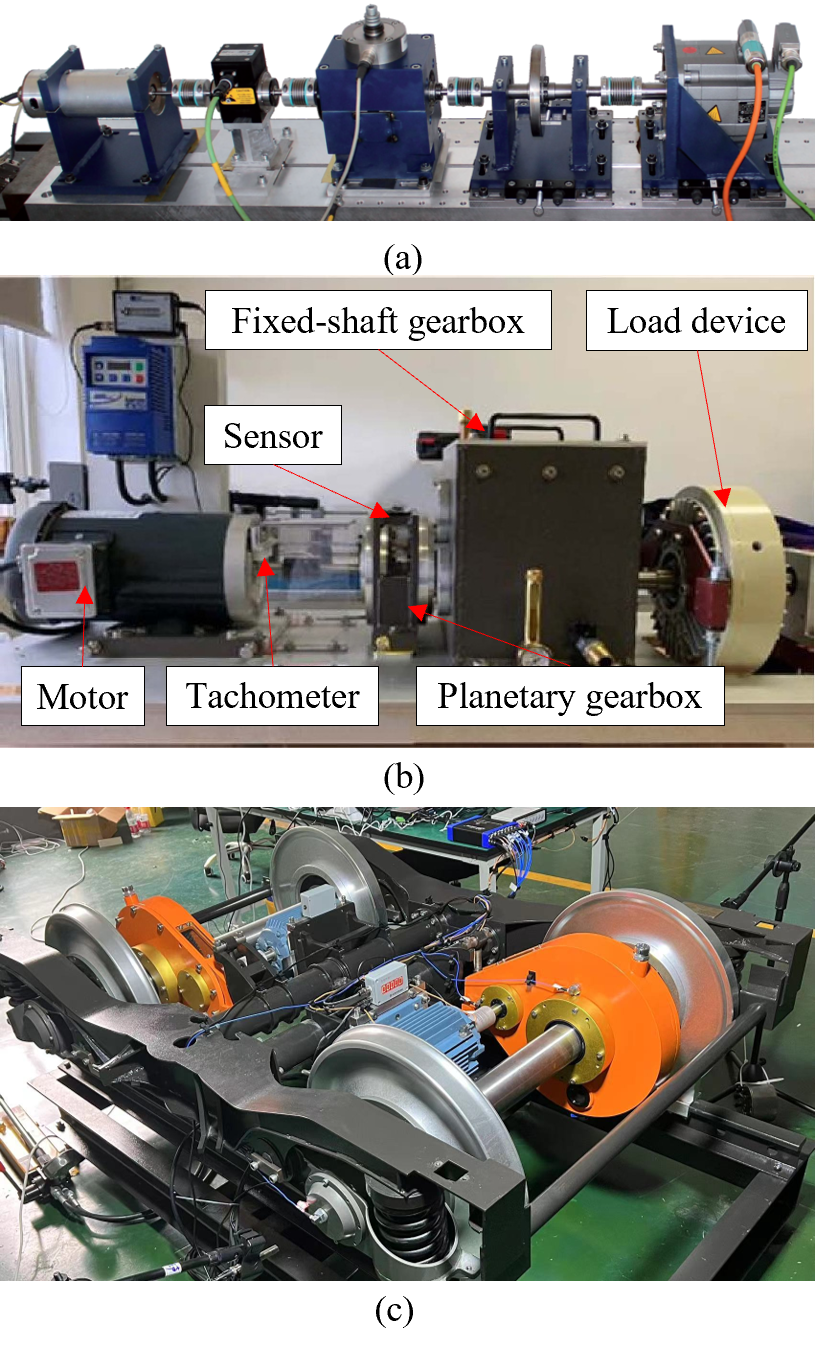}
\caption{Experimental platforms. (a) Structure of the PU bearing experimental platform. (b) Structure of the WT-Planetary gearbox experimental platform.  (c) Structure of the BJTU-RAO bogie experimental platform.}
\label{fig_exper}
\end{minipage}\hfill
\begin{minipage}[c]{.55\linewidth}
\centering
\captionsetup{font=small}
\begingroup
\captionof{table}{Health conditions of the PU bearing dataset.\label{table_PU}}
  \centering\small\setlength{\tabcolsep}{4pt}
  \begin{tabular}{lll}
    \toprule
    Health condition          & Label & State  \\
    \midrule
    Normal state              & 0     & K002 \\
    Outer race fault      & 1     & KA15 \\
    Outer race fault     & 2     & KA16 \\
    Outer race fault     & 3     & KA22 \\
    Outer race fault      & 4     & KA30 \\
    Outer race and inner race fault      & 5     & KB23 \\
    Outer race and inner race fault        & 6     & KB24 \\
    Outer race and inner race fault       & 7     & KB27 \\
    Inner race fault            & 8    & KI14 \\
    Inner race fault            & 9    & KI16 \\
    Inner race fault & 10    & KI17 \\
    Inner race fault & 11    & KI18 \\
    Inner race fault        & 12    & KI21 \\
    \bottomrule
  \end{tabular}\par\endgroup
\vspace{9pt}
\begingroup
\captionof{table}{Health conditions of the WT-Planetary gearbox dataset\label{table_WT}}
\centering\small
\setlength{\tabcolsep}{4pt}
\begin{tabular}{lll}
\toprule
Health condition & Label & State \\
\midrule
Broken tooth at 20~Hz       & 0 & B1\_20 \\
Broken tooth at 30~Hz       & 1 & B1\_30 \\
Missing tooth at 20~Hz      & 2 & M1\_20 \\
Missing tooth at 30~Hz      & 3 & M1\_30 \\
Normal state at 20~Hz       & 4 & N1\_20 \\
Normal state at 30~Hz       & 5 & N1\_30 \\
Root crack at 20~Hz         & 6 & R1\_20 \\
Root crack at 30~Hz         & 7 & R1\_30 \\
Tooth surface wear at 20~Hz & 8 & W1\_20 \\
Tooth surface wear at 30~Hz & 9 & W1\_30 \\
\bottomrule
\end{tabular}\par\endgroup
\vspace{9pt}
\begingroup
\captionof{table}{Health conditions of the BJTU-RAO bogie dataset\label{table_BJRO}}
\centering\small
\setlength{\tabcolsep}{4pt}
\begin{tabular}{@{}lll@{}}
\toprule
Health condition & Label & State \\
\midrule
Normal state          & 0 & M0\_G0\_LA0\_RA0\_20Hz+10kN \\
Inner race fault      & 1 & M0\_G0\_LA1\_RA0\_20Hz+10kN \\
Outer race fault      & 2 & M0\_G0\_LA2\_RA0\_20Hz+10kN \\
Rolling element fault & 3 & M0\_G0\_LA3\_RA0\_20Hz+10kN \\
Cage fault            & 4 & M0\_G0\_LA4\_RA0\_20Hz+10kN \\
Normal state          & 5 & M0\_G0\_LA0\_RA0\_40Hz+10kN \\
Inner race fault      & 6 & M0\_G0\_LA1\_RA0\_40Hz+10kN \\
Outer race fault      & 7 & M0\_G0\_LA2\_RA0\_40Hz+10kN \\
Rolling element fault & 8 & M0\_G0\_LA3\_RA0\_40Hz+10kN \\
Cage fault            & 9 & M0\_G0\_LA4\_RA0\_40Hz+10kN \\
\bottomrule
\end{tabular}\par\endgroup
\end{minipage}
\end{figure}

The PU bearing dataset was provided by the Chair of Design and Drive Technology, Paderborn University \citep{lessmeier2016condition}. The used bearing test rig is shown in Figure~\ref{fig_exper}(a). The test bench consists of an electric motor, a torque measurement shaft, a rolling bearing test module, a flywheel, and a load motor. This dataset contains multiple fault types from 32 bearings, including both artificially induced and naturally occurring damage. In this study, the selected conditions include one healthy bearing and bearings with naturally occurring damage for classification. The detailed fault parameters of the selected bearings are listed in Table~\ref{table_PU}.

The WT-Planetary gearbox dataset was collected from a gearbox test rig developed by Beijing Jiaotong University \citep{Liu_2024}, as shown in Figure~\ref{fig_exper}(b). The test rig consists of a planetary gearbox, a fixed-axis gearbox, an electric motor, and a loading device. During the experiments, the sampling frequency of all channels was set to 48 kHz. A total of 10 vibration signal datasets corresponding to different gear health conditions are used for evaluation, as detailed in Table~\ref{table_WT}. 

The BJTU-RAO bogie dataset was provided by the State Key Lab of Advanced Rail Autonomous
Operation at Beijing Jiaotong University \citep{DING2024111175}. This dataset comprises multisensor data collected from the drivetrain system of a metro train bogie under fault simulation experiments, covering 51 distinct health conditions. In this study, the bearing fault data from the left axle box under a load condition of 10 kN are utilized. A total of 10 health categories are considered, and the corresponding class descriptions are summarized in Table~\ref{table_BJRO}.

\begin{table}[!htbp]
  \centering\small\setlength{\tabcolsep}{10pt}
  \caption{Network architecture parameters.}
  \label{tab:network}
  \begin{tabular}{llcccc}
    \toprule
    Layer & Type & Kernel size & Stride & Channel & Output dimension \\
    \midrule
    $\Phi_1$ & Convolution
      & $31\times1$ & $1\times1$ & 32 & $32\times2048$ \\
    $P_1$ & Average pooling
      & $2\times1$  & $2\times1$ & -- & $32\times1024$ \\
    $\Phi_2$ & Convolution
      & $31\times1$ & $1\times1$ & 32 & $32\times1024$ \\
    $P_2$ & Average pooling
      & $2\times1$  & $2\times1$ & -- & $32\times512$ \\
    $\Phi_3$ & Convolution
      & $31\times1$ & $1\times1$ & 32 & $32\times512$ \\
    $P_3$ & Average pooling
      & $2\times1$  & $2\times1$ & -- & $32\times256$ \\
    $D_3$ & Deconvolution
      & $31\times1$ & $2\times1$ & 32 & $32\times512$ \\
    $D_2$ & Deconvolution
      & $31\times1$ & $2\times1$ & 32 & $32\times1024$ \\
    $D_1$ & Deconvolution
      & $31\times1$ & $2\times1$ & 1  & $1\times2048$ \\
    \bottomrule
  \end{tabular}
\end{table}

To better simulate the influence of noise encountered in practical industrial environments, inspired by \citet{Lv10934019}, Gaussian noise with signal-to-noise ratios (SNRs) of 5~dB, 0~dB, and $-5$~dB is firstly added to the original signals. These settings are used to simulate weak, medium, and strong noise interference conditions, respectively. After that, for each health condition, the raw data sequences are segmented into overlapping samples using a sliding window of length 2048, with an overlap ratio of 50\% between adjacent segments. A total of 240, 400, and 400 samples are obtained for each health condition in the PU bearing dataset, WT-Planetary gearbox dataset, and BJTU-RAO bogie dataset, respectively. Considering that vibration signals of rotating machinery are continuously collected over time, all samples are split into training and testing sets in temporal order \citep{ZHAO2020224}. The first 40\% of the samples in each health condition constitute the training set, and the remaining 60\% constitute the test set, resulting in a training-to-test ratio of 4:6. 
\subsection{Experimental setting and model configuration}

LaplaceMENet is implemented using PyTorch 2.8.0 and Python 3.9.19. All experiments were carried out on a workstation running Windows 10 and equipped with an NVIDIA GeForce RTX 3050 GPU. The final diagnostic accuracy reported for each model is the average accuracy over ten independent trials evaluated on the same test set.

The proposed network consists of Laplace norm unrolling layers, a multi-layer energy extraction layer, and a final classifier. The corresponding architectural hyperparameters are summarized in Table~\ref{tab:network}. The hyperparameters used for training are set as follows: the number of epochs is 100, the batch size is 32, and the weight decay is $1 \times 10^{-5}$. The learning rate was set to $1 \times 10^{-3}$ for the first 50 epochs and decreased to $1 \times 10^{-4}$ for the remaining 50 epochs. The Adam optimizer is used for optimization.

\begin{table}[!htbp]
\centering\small\setlength{\tabcolsep}{10pt}
\caption{Diagnostic accuracy of each model on three test bench datasets (Order 4:6).}
\label{tab:accuracy}
\renewcommand{\arraystretch}{1.2}
\setlength{\tabcolsep}{10pt}
\small
\begin{tabular}{ll ccc}
\toprule
\multirow{2}{*}{Dataset} & \multirow{2}{*}{Model} & \multicolumn{3}{c}{Average testing accuracy $\pm$ STD (\%)} \\
\cmidrule(lr){3-5}
 & & 5~dB & 0~dB & $-5$ dB \\
\midrule
\multirow{8}{*}{PU}
 & LiConvFormer & 93.89$\pm$1.00 & 85.65$\pm$1.63 & 65.67$\pm$2.53 \\
 & MWA-CNN      & 89.72$\pm$2.99 & 84.88$\pm$2.65 & 66.44$\pm$3.41 \\
 & WKN          & 89.79$\pm$1.87 & 74.65$\pm$2.14 & 58.07$\pm$2.43 \\
 & TFN          & 90.78$\pm$1.29 & 79.36$\pm$2.48 & 56.68$\pm$3.39 \\
 & NISTA-Net    & 85.09$\pm$1.05 & 78.83$\pm$0.58 & 48.12$\pm$2.32 \\
 & CISTA-Net    & 94.64$\pm$2.29 & 89.27$\pm$2.50 & 74.12$\pm$2.52 \\
 & GADMM-Net    & 96.03$\pm$0.59 & 92.40$\pm$0.81 & 77.33$\pm$1.27 \\
 & LaplaceMENet & \textbf{99.09}$\pm$\textbf{0.21} & \textbf{97.16}$\pm$\textbf{0.43} & \textbf{86.82}$\pm$\textbf{0.72} \\
\midrule
\multirow{8}{*}{WT-Planetary}
 & LiConvFormer & 89.89$\pm$1.49 & 82.90$\pm$1.35 & 67.51$\pm$1.61 \\
 & MWA-CNN      & 92.28$\pm$1.55 & 88.40$\pm$1.36 & 72.16$\pm$2.61 \\
 & WKN          & 93.43$\pm$0.42 & 83.91$\pm$1.05 & 63.45$\pm$1.28 \\
 & TFN          & 94.34$\pm$0.56 & 88.77$\pm$0.65 & 73.08$\pm$1.01 \\
 & NISTA-Net    & 60.38$\pm$0.91 & 55.11$\pm$0.91 & 42.22$\pm$0.99 \\
 & CISTA-Net    & 95.28$\pm$0.72 & 89.23$\pm$0.68 & 69.93$\pm$1.96 \\
 & GADMM-Net    & 94.05$\pm$0.75 & 90.68$\pm$0.42 & 77.79$\pm$\textbf{0.38} \\
 & LaplaceMENet & \textbf{98.47}$\pm$\textbf{0.20} & \textbf{95.23}$\pm$\textbf{0.40} & \textbf{83.08}$\pm$1.15 \\
\midrule
\multirow{8}{*}{BJTU-RAO}
 & LiConvFormer & 92.03$\pm$0.86 & 86.50$\pm$0.89 & 73.96$\pm$1.26 \\
 & MWA-CNN      & 93.13$\pm$1.02 & 86.27$\pm$1.30 & 78.17$\pm$2.48 \\
 & WKN          & 91.51$\pm$0.99 & 80.87$\pm$1.03 & 59.04$\pm$1.26 \\
 & TFN          & 91.63$\pm$0.57 & 84.31$\pm$0.79 & 67.28$\pm$1.13 \\
 & NISTA-Net    & 88.94$\pm$0.39 & 89.35$\pm$1.80 & 69.07$\pm$0.91 \\
 & CISTA-Net    & 93.73$\pm$0.86 & 89.22$\pm$0.68 & 78.15$\pm$1.03 \\
 & GADMM-Net    & 95.48$\pm$0.34 & 89.98$\pm$0.66 & 77.82$\pm$0.55 \\
 & LaplaceMENet & \textbf{98.43}$\pm$\textbf{0.15} & \textbf{96.85}$\pm$\textbf{0.27} & \textbf{89.28}$\pm$\textbf{0.51} \\
\bottomrule
\end{tabular}
\end{table}

\subsection{Diagnostic performance analysis}
The proposed model is evaluated against seven state-of-the-art models. Among them,  LiConvFormer \citep{LiConvFormer} is a transformer-based improved model; MWA-CNN \citep{MWA-CNN}, TFN \citep{TFN}, and WKN \citep{WKN} are advanced interpretable models; while NISTA-Net \citep{NISTA-Net}, CISTA-Net \citep{CISTA-Net}, and GADMM-Net \citep{GADMM-Net} are interpretable algorithm unrolling architectures. The architectures, hyperparameter settings, and data preprocessing methods of the above comparison models are consistent with those reported in their original publications.
The detailed classification results on the three benchmark datasets are summarized in Table~\ref{tab:accuracy}. It can be observed that LaplaceMENet consistently achieves higher diagnostic accuracy than all comparison models across all experimental settings and noise levels. In particular, under the strong noise condition (SNR = $-5$~dB), LaplaceMENet surpasses the second-best model by 9.49\%, 5.29\%, and 11.11\% on the three datasets, respectively. Meanwhile, LaplaceMENet also achieves the lowest standard deviation in all cases except on the WT-Planetary dataset at $-5$~dB, where GADMM-Net has a standard deviation of 0.38\% compared with 1.15\% for LaplaceMENet. Despite this greater variability, LaplaceMENet achieves a mean accuracy of 83.08\%, exceeding that of GADMM-Net by 5.29\%. 

LiConvFormer exhibits lower diagnostic performance than LaplaceMENet across the evaluated experiments. Furthermore, unlike the proposed model, its network architecture lacks inherent interpretability. MWA-CNN, WKN, and TFN improve the interpretability of conventional deep learning models by incorporating interpretable signal processing operations, to replace one or more convolutional layers. Although the coefficients produced by these interpretable layers possess clear physical meanings, they are subsequently processed by conventional neural network layers, causing the physical interpretability of the learned features to gradually diminish. NISTA-Net and CISTA-Net belong to the same family of algorithm unrolling networks, whereas GADMM-Net is derived from the general convolutional sparse coding (GCSC) model framework. Although these models possess inherent interpretability, they consistently achieve lower diagnostic accuracy than LaplaceMENet. A possible explanation is that the unrolling architecture derived from the Laplace norm regularized minimization problem provides a more effective sparse representation of fault-related signals, while the proposed model utilizes the sparse features captured across multiple unrolling stages.

\begin{figure}[!htbp]
\centering
\includegraphics[width=.95\linewidth]{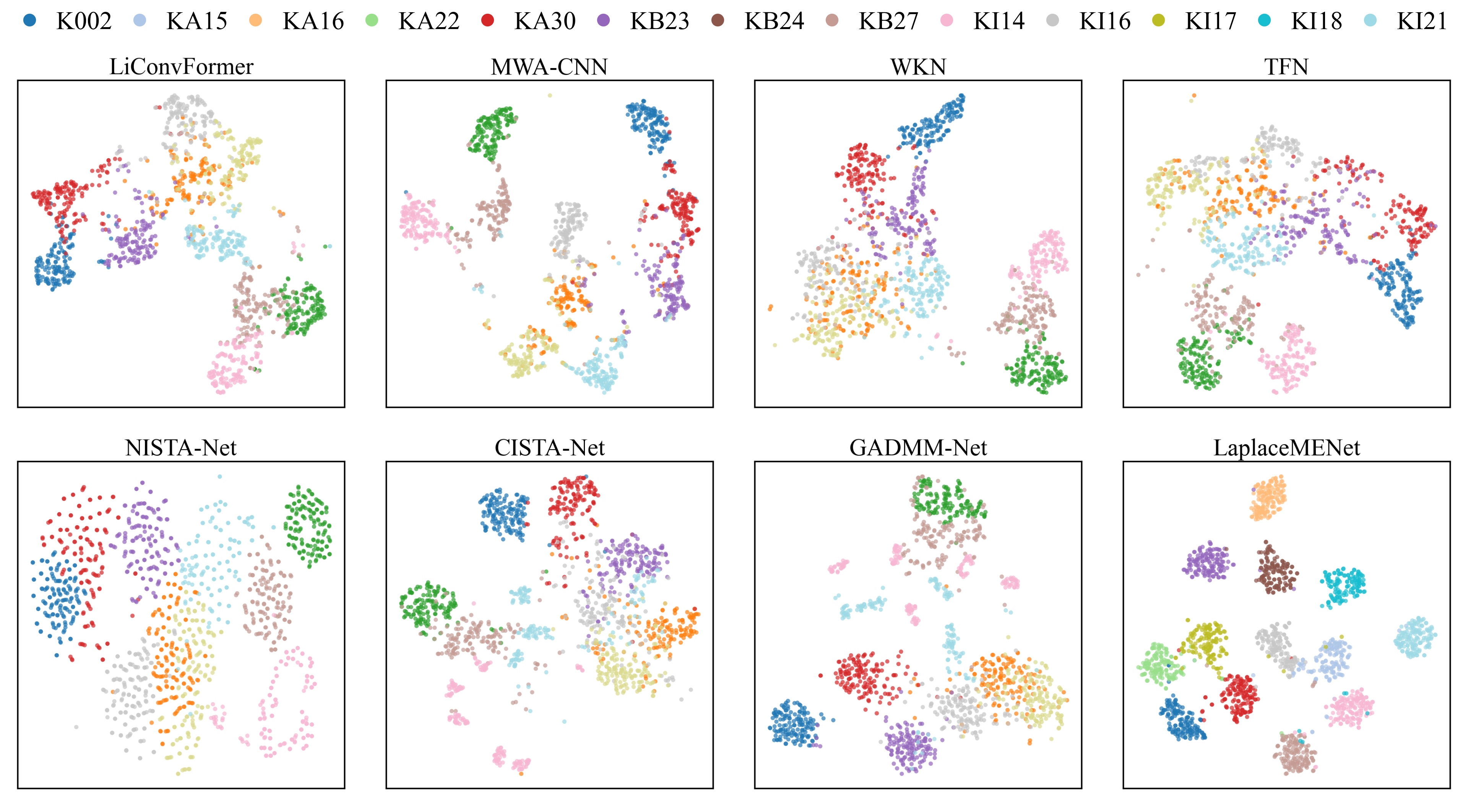}
\caption{Feature visualization via t-SNE of each model.}
\label{tsne_pu}
\end{figure}

To further investigate the feature extraction capability of each model, t-distributed stochastic neighbor embedding (t-SNE) \citep{van2008visualizing} is employed to visualize the feature distributions of different models on the PU bearing dataset under the 0~dB noise condition. Figure~\ref{tsne_pu} presents the clustering results of each model in this case. Compared with the competing models, the proposed model produces more compact intra-class distributions and better inter-class separation, thereby enabling more accurate discrimination among different health conditions.

\begin{figure}[!htbp]
    \centering
    \includegraphics[width=1\linewidth]{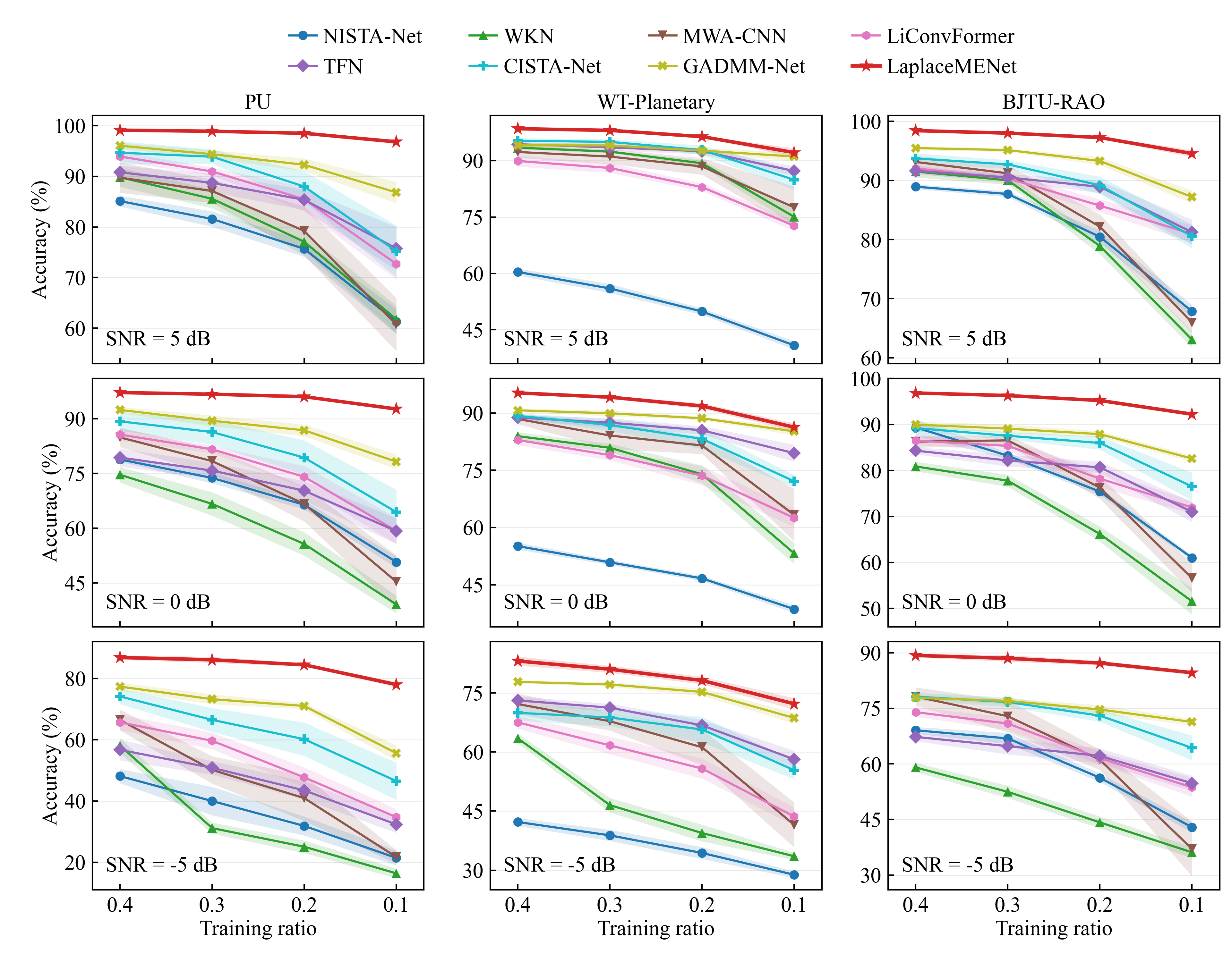}
    \caption{Diagnostic accuracies of each model at different training ratios and SNR.}
    \label{fig_training_size}
\end{figure}

\subsection{Training set size requirement}
In this experiment, the proportion of training samples is gradually reduced from 0.4 to 0.3, 0.2, and 0.1. Meanwhile, Gaussian noise with SNRs of 5~dB, 0~dB, and $-5$~dB is added to each sample to further increase the difficulty of fault diagnosis. Accordingly, the diagnostic accuracies of each model are presented in Figure~\ref{fig_training_size} to provide performance comparison.

Obviously, reducing the size of the training set leads to a decline in the diagnostic accuracy of all models. LaplaceMENet consistently achieves the highest diagnostic accuracy across all training ratios and SNR levels. Even under the most challenging 1:9 training-to-testing split, the performance of LaplaceMENet remains better than that of GADMM-Net. For example, under the $-5$~dB noise condition, LaplaceMENet outperforms GADMM-Net by 3.59\% on the WT-Planetary gearbox dataset. A possible reason is that LaplaceMENet inherits the superior sparsity promoting capability of Laplace norm regularization through the algorithm unrolling framework. This prior knowledge provides additional guidance for feature learning, thereby reducing the model's dependence on large-scale training samples while simultaneously enhancing its robustness to noise.

\subsection{Model parameters and inference time}
In addition to diagnostic accuracy, model complexity and inference efficiency are also important criteria for evaluating IFD models. Table~\ref{tab:params_inference_mb} presents a comparison of the model parameters and inference time of different models. Although LaplaceMENet contains more parameters than CISTA-Net and a parameter count comparable to GADMM-Net, it achieves a noticeably faster inference speed than both algorithm unrolling networks.

\begin{table}[!htbp]
    \centering\small\setlength{\tabcolsep}{10pt}
    \caption{Comparison of parameter storage and inference time.}
    \label{tab:params_inference_mb}
    \small
    \setlength{\tabcolsep}{10pt}
    \begin{tabular}{lrr}
        \toprule
        Method & Params (MB) & Inference time (s) \\
        \midrule
        LiConvFormer & 1.2313 & 0.2880 \\
        MWA-CNN & 5.2898 & 0.2960 \\
        WKN & 14.6812 & 0.9347 \\
        TFN & 0.7136 & 0.7644 \\
        NISTA-Net & 0.8924 & 0.3077 \\
        CISTA-Net & 0.1046 & 1.0565 \\
        GADMM-Net & 0.4785 & 0.7988 \\
        LaplaceMENet & 0.4970 & 0.3701 \\
        \bottomrule
    \end{tabular}
\end{table}

\subsection{Ablation study}

\begin{figure}[!htbp]
    \centering
    \includegraphics[width=.62\linewidth]{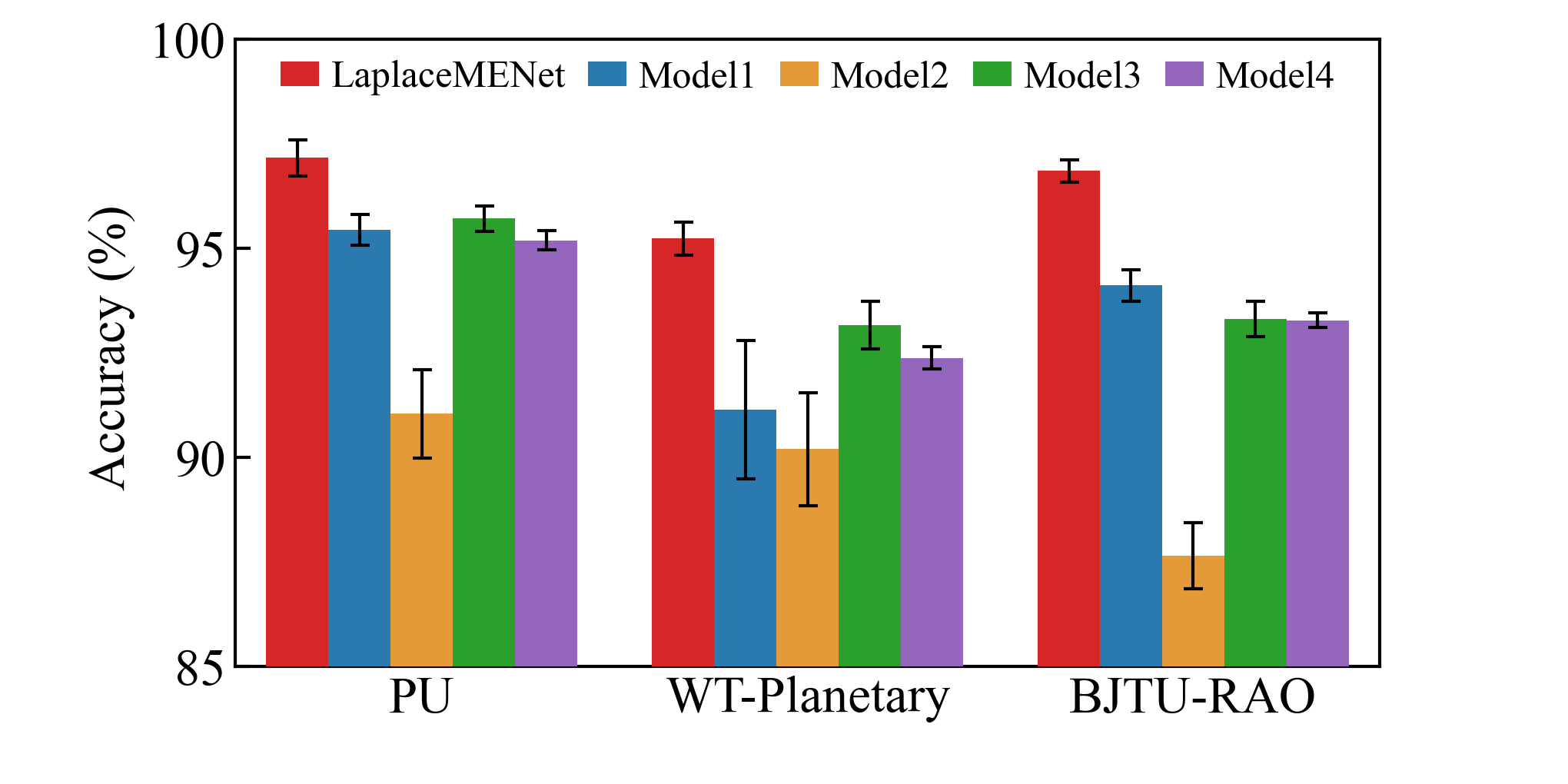}
    \caption{Ablation experimental results.}
    \label{fig:ablation}
\end{figure}

The ablation study is conducted to verify the effectiveness of the proposed multi-layer energy extraction strategy and the Laplace norm. Specifically, Model 1 uses only the energy descriptor extracted from the final unrolling layer for fault classification. Model 2 directly applies conventional global average pooling to the sparse features obtained from the three unrolling layers before feeding them into the classifier. In Model 3, the Laplace norm is replaced with the \(l_1\) norm, while the remaining network design and training parameters remain unchanged. Similarly, Model 4 introduces the nonconvex \(l_p\) norm with \(p=0.5\), and its unrolling layers are designed based on the Generalized Iterated Shrinkage Algorithm proposed by \citet{Zuo_2013_ICCV}. The proposed model and the four ablation variants are evaluated on the three benchmark datasets under the 0~dB noise condition, and the corresponding classification results are compared as shown in Figure~\ref{fig:ablation}. The comparison with Model 1 demonstrates that incorporating sparse energy descriptors from multiple unrolling layers is more effective than using only the energy descriptor from the final layer. By exploiting the fault-related information captured at multiple layers of the unrolling network, the proposed multi-layer strategy achieves an improvement of 1.72\%--4.09\% in classification accuracy across different datasets. Notably, even when using only the features extracted from the final unrolling layer, Model 1 still achieves higher diagnostic accuracy than the aforementioned comparative models. Then, the results of Model 2 indicate that applying global average pooling to the sparse coefficients learned by the unrolling network leads to a loss of discriminative information. As a result, the diagnostic accuracy decreases by approximately 5.03\%--9.20\% across three datasets. Finally, the results of Model 3 and Model 4 demonstrate that, within the proposed unrolling network framework, the unrolling layers constructed from the Laplace norm regularized minimization problem achieve the best diagnostic performance, outperforming those based on the \(l_1\) and \(l_p\) norms by 1.45\%--3.54\% and 1.97\%--3.57\%, respectively.

\Needspace{18\baselineskip}
\subsection{Hyperparameter analysis}
In this section, the effects of the model hyperparameters on diagnostic performance are evaluated. Specifically, the average classification accuracy on the three datasets under the 0~dB noise condition is used as the performance benchmark. Meanwhile, the computational cost is quantified by the average single-step training time of the model.

\begin{figure}[!t]
    \centering
    \includegraphics[width=.59\linewidth]{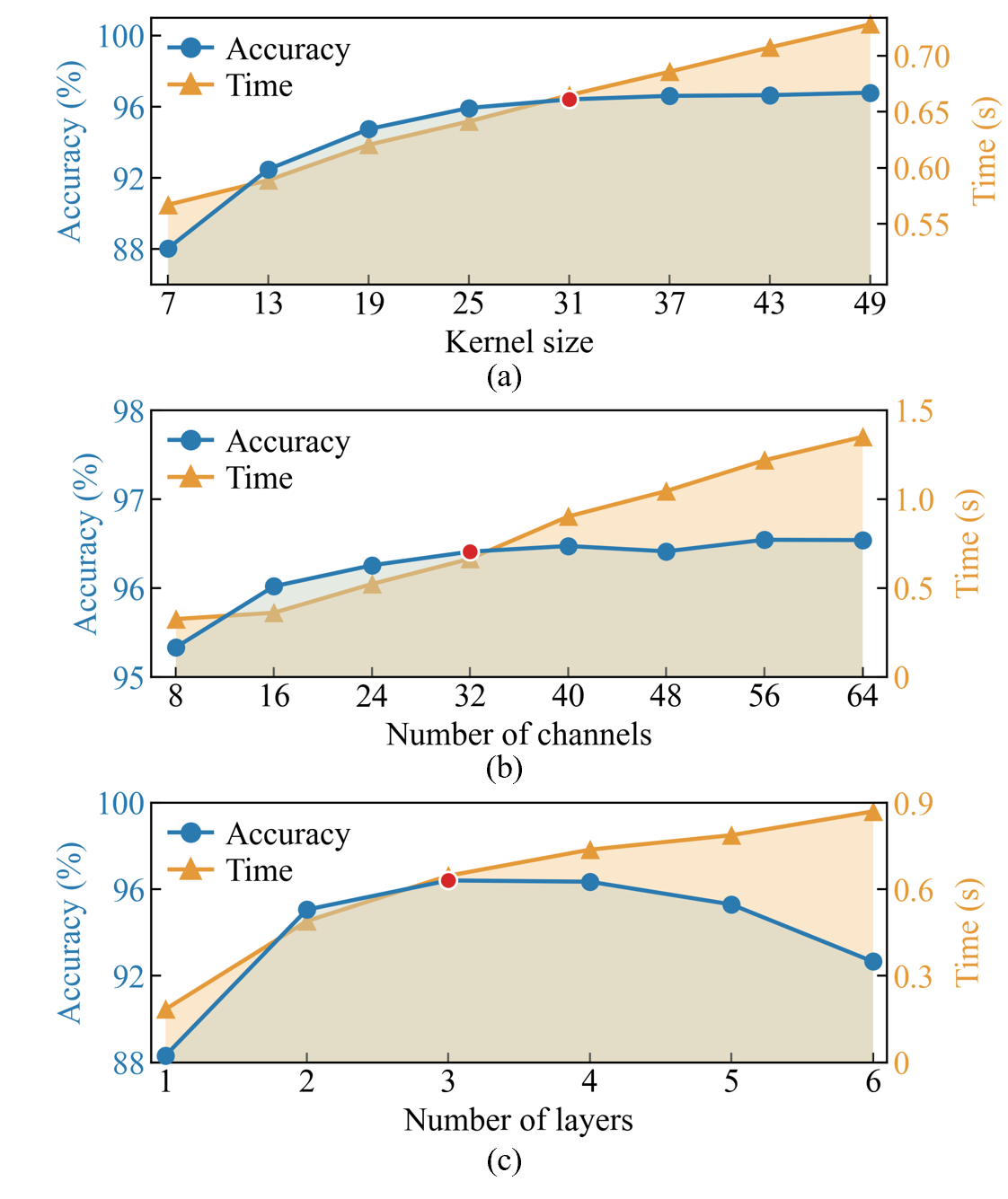}
    \caption{Accuracy comparison under different model architecture hyperparameters. (a) Convolutional kernel sizes. (b) Convolutional channels. (c) Number of layers.}
    \label{fig:fig_hyper}
\end{figure}

(1) Kernel Size: The kernel size of convolution operator determines the size of the features learned by the network and therefore plays an important role in feature learning. Larger kernels are capable of capturing broader contextual information; however, they also increase model complexity and computational cost, resulting in longer training time. Therefore, the kernel size should be carefully selected to balance feature extraction capability and computational efficiency. As shown in Figure~\ref{fig:fig_hyper}(a), a kernel size of 31 yields relatively high test accuracy while maintaining a moderate computational cost, providing the best trade-off between diagnostic performance and efficiency.

(2) Number of Channels: Similarly, increasing the number of convolutional channels enables the model to capture richer feature representations; however, an excessive number of channels also leads to increased training time. As shown in Figure~\ref{fig:fig_hyper}(b), a channel number of 32 is selected as a trade-off between performance and computational cost.

\begin{figure}[!t]
    \centering
    \includegraphics[width=.62\linewidth]{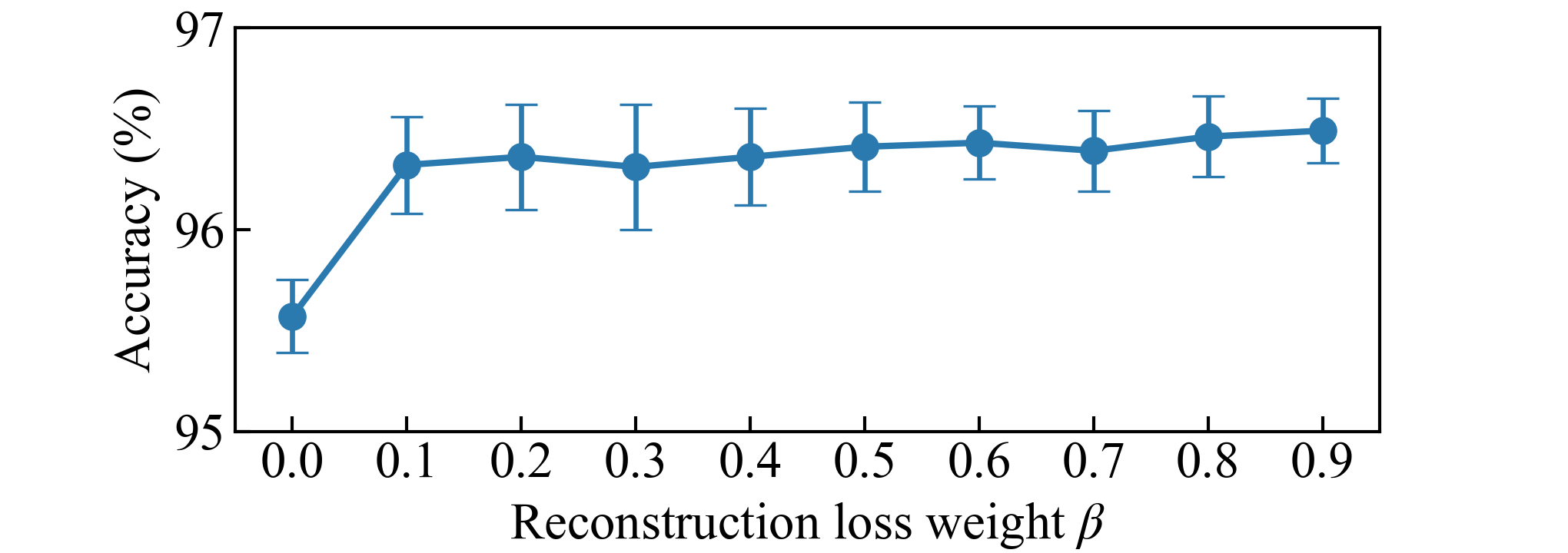}
    \caption{Accuracy comparison with different reconstruction loss weight.}
    \label{fig:fig_alpha}
\end{figure}

(3) Number of Layers: The number of unrolling layers plays a crucial role in the architectural design of the model and affects the training time. As shown in Figure~\ref{fig:fig_hyper}(c), relatively high diagnostic accuracy is achieved when the number of unrolling layers is set to 3 or 4. However, beyond 3 layers, no significant performance improvement can be observed, and further increasing the unrolling layer leads to overfitting and degraded performance.

\Needspace{10\baselineskip}
(4) Reconstruction Loss Weight: In the network design, a reconstruction loss is introduced to promote joint learning between signal reconstruction and signal classification, thereby enhancing the interpretability of the network outputs \citep{CISTA-Net}. To further investigate the impact of the reconstruction loss weight $\beta$, the proposed model is evaluated under different values of $\beta$ on the test set, as shown in Figure~\ref{fig:fig_alpha}. The experimental results indicate that incorporating the reconstruction loss effectively improves the learning capability of the model, while the ratio between the reconstruction loss and the classification loss has a negligible effect in the considered scenarios. Therefore, the weight of the reconstruction loss is empirically set to 0.5.

\clearpage
\subsection{Feature analysis from the unrolling layers}

\begin{figure}[!htbp]
    \centering
    \includegraphics[width=.69\linewidth]{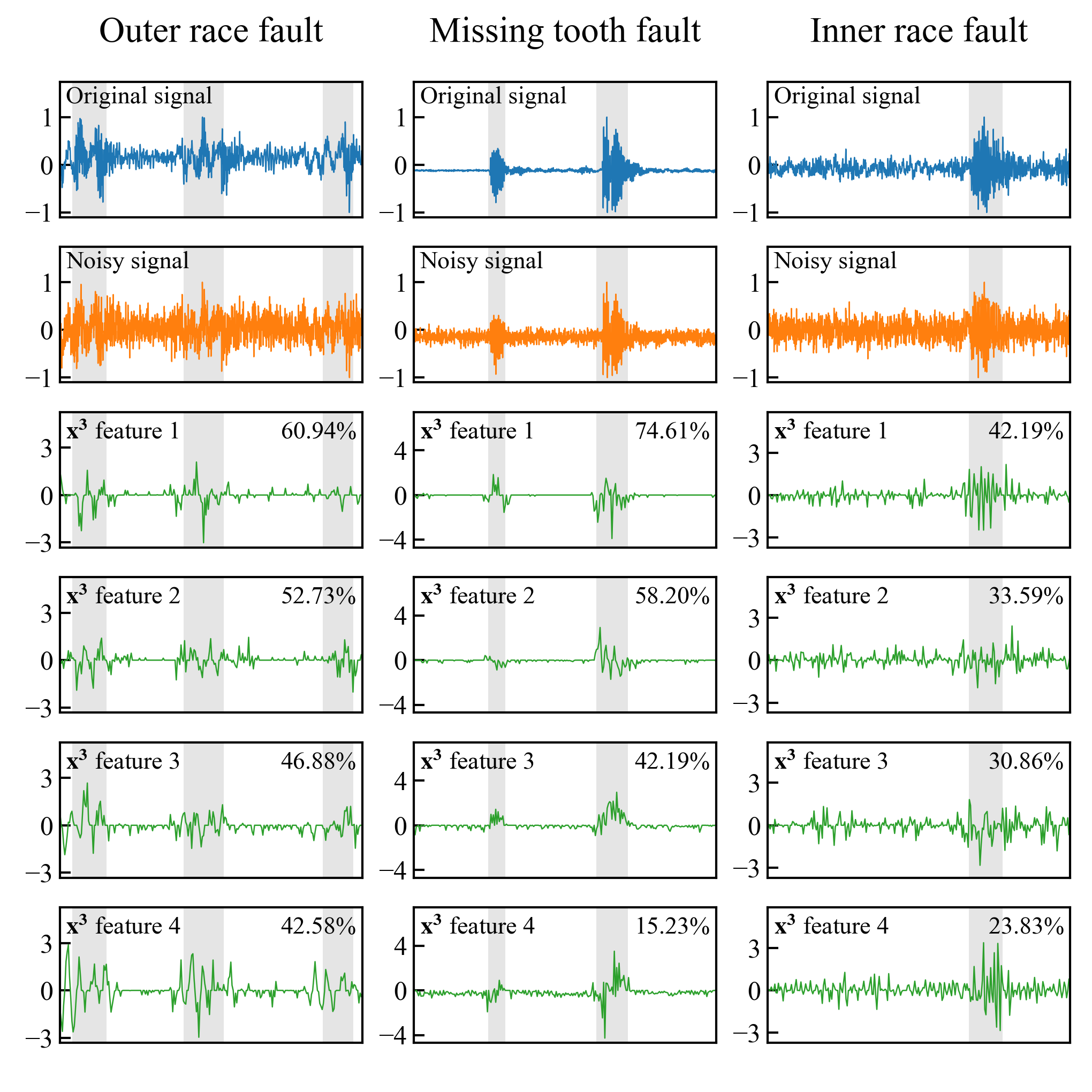}
    \caption{Original and noisy signals for different fault samples, together with the sparse features extracted by the final unrolled layer and their corresponding sparsity ratios.}
    \label{fig:fig_feature_sparisty}
\end{figure}

\begin{table}[!htbp]
\centering\small\setlength{\tabcolsep}{10pt}
\caption{Sparsity ratios of different unrolling layer features of LaplaceMENet.}
\label{tab:sparsity}
\renewcommand{\arraystretch}{1.2}
\setlength{\tabcolsep}{10pt}
\small
\begin{tabular}{l ccc}
\toprule
\multirow{2}{*}{Dataset} & \multicolumn{3}{c}{Sparsity ratio (\%)} \\
\cmidrule(lr){2-4}
 & $\mathbf{x}^1$ & $\mathbf{x}^2$ & $\mathbf{x}^3$ \\
\midrule
PU           & 50.74 & 60.73 & 50.79 \\
WT-Planetary & 57.82 & 64.25 & 47.06 \\
BJTU-RAO     & 33.70 & 42.44 & 28.13 \\
\bottomrule
\end{tabular}
\end{table}

This section analyzes the feature outputs of the unrolled layers of the models obtained on the three datasets under the 0~dB noise condition. The developed LaplaceMENet contains three unrolling layers. For each unrolling layer, the average sparsity of all output features was calculated, where sparsity is defined as the proportion of zero-valued elements. The results are summarized in Table~\ref{tab:sparsity}. The statistical results in the table indicate that the features obtained by LaplaceMENet exhibit varying degrees of sparsity. Then, representative fault samples and their corresponding sparse features $\mathbf{x}^3$ are selected and shown in Figure~\ref{fig:fig_feature_sparisty}. These samples include one outer race fault (label 2 from the PU bearing dataset), one missing tooth fault (label 2 from the WT-Planetary gearbox dataset), and one inner race fault (label 6 from the BJTU-RAO bogie dataset). The four sparse features corresponding to each sample are selected at equally spaced intervals after ranking them by sparsity ratio from highest to lowest. The sparsity ratio of each feature is shown in the upper-right corner of its subplot. As shown in Figure~\ref{fig:fig_feature_sparisty}, when prominent fault impulses (highlighted by the shaded regions) are present in the original signal, the sparse features obtained by LaplaceMENet tend to be concentrated around these impulses. This also provides some interpretability for the superior diagnostic performance of LaplaceMENet.

\section{Conclusion} \label{s5}
In this study, a novel LaplaceMENet model is proposed. The backbone architecture is derived from the iterative difference soft thresholding (IDST) algorithm for solving the regularization Laplace norm minimization problem. Therefore, the design of LaplaceMENet is inherently interpretable. In addition, a multi-layer energy extraction mechanism is introduced to exploit the sparse features obtained from multiple unrolling layers, further improving diagnosis performance. Extensive experiments on the PU bearing dataset, WT-Planetary gearbox dataset, and BJTU-RAO bogie dataset demonstrate that LaplaceMENet achieves higher diagnostic accuracy, lower requirements on training sample size, and improved noise robustness compared with several state-of-the-art IFD models. In addition, the selection of hyperparameters for LaplaceMENet and the output features of its unrolling layers are analyzed and discussed. 

Nevertheless, the proposed model still requires further improvement. In this study, LaplaceMENet was evaluated under constant-speed conditions. Future research will evaluate the performance of LaplaceMENet under variable-speed conditions. In addition, for fault diagnosis across operating conditions and machines, future study will explore domain adaptation methods using LaplaceMENet as a feature extractor combined with adversarial training or a maximum mean discrepancy (MMD) loss function.

\section*{Author contributions}
\noindent \textbf{Haoran Sun} Conceptualization, Methodology, Investigation, Software, Validation, Visualization, Writing - original draft, Writing - review \& editing. \textbf{Jinduo Zhang} Data curation, Software. \textbf{Tianyu Han} Writing -- review \& editing. \textbf{Lei Qian} Data curation. \textbf{Xi Shi} Funding acquisition, Project administration, Supervision.

\section*{Declaration of conflicting interests}
The authors declared no potential conflicts of interest with respect to the research, authorship, and/or publication of this article.

\section*{Funding}
This work was supported by the National Key Research and Development Program of China under 2025YFE0199300.

\Needspace{8\baselineskip}
\section*{ORCID iDs}
\noindent\begin{tabular}{@{}ll@{}}
Haoran Sun & \href{https://orcid.org/0000-0003-4736-4963}{0000-0003-4736-4963}\\
Jinduo Zhang & \href{https://orcid.org/0009-0005-5123-9964}{0009-0005-5123-9964}\\
Tianyu Han & \href{https://orcid.org/0000-0002-6837-4901}{0000-0002-6837-4901}\\
Lei Qian & \href{https://orcid.org/0009-0002-2428-4602}{0009-0002-2428-4602}\\
Xi Shi & \href{https://orcid.org/0000-0002-5613-7861}{0000-0002-5613-7861}
\end{tabular}

\clearpage
\setlength{\bibsep}{4pt plus 1pt}
\renewcommand{\bibfont}{\normalsize}

\end{document}